\documentclass[aps,prl,reprint,amsmath,amssymb,superscriptaddress,nofootinbib,notitlepage,nobibnotes]{revtex4-2}
\usepackage{amsmath,amssymb,graphicx,xcolor,tikz}
\usepackage[colorlinks=true,linkcolor=blueink,citecolor=blueink,urlcolor=blueink]{hyperref}
\definecolor{blueink}{HTML}{154B73}
\definecolor{darkteal}{HTML}{006C6A}
\definecolor{rust}{HTML}{A23F20}
\definecolor{faint}{HTML}{D7E1E8}
\definecolor{ink}{HTML}{132F44}
\newcommand{\E}{\mathbb E}
\providecommand{\tr}{\operatorname{Tr}}
\providecommand{\ket}[1]{|#1\rangle}
\providecommand{\bra}[1]{\langle#1|}
\providecommand{\id}{\mathrm{id}}
\newcommand{\lb}{\log_2}

\providecommand{\eps}{\varepsilon}
\providecommand{\C}{\mathbb C}

\newcommand{\arx}[1]{\href{https://arxiv.org/abs/#1}{arXiv:#1}}
\newcommand{\topic}[1]{\par\emph{#1.}---}
\newcommand{\questionhead}[1]{\par\emph{#1}---}
\newif\ifwithsupp
\ifdefined\LetterOnly\withsuppfalse\else\withsupptrue\fi
\newcommand{\papername}{Quantum Memory for Learning to Decode a Qubit}
\newcommand{\paperabs}{How much quantum memory is needed to learn a qubit decoder? We allow joint training on $n$ pairs and unlimited classical storage. For Haar encodings with accessible and erased dimensions $d,e$, the optimal mean entanglement fidelity is $(n+de/2)/(n+2de)+o(1)$ uniformly in $n$ as $d/e\to\infty$ if the receiver keeps $o(e^2\log_2(d/e))$ qubits. The same curve holds in the worst case for reversible subsystem codes. At fixed fidelity $1/4<f<1$, the memory needed to save a fixed fraction of pairs suffices, up to constants, to cut the sample cost from order $de$ to order $e^2$.}

\begin{document}
\title{\papername}

\author{Zhe-fei Yu}
\affiliation{Kavli Institute for Theoretical Sciences (KITS), University of Chinese Academy of Sciences, Beijing 100190, China}

\author{Peng-Xiang Hao}
\email{pxhao@himis-sz.cn}
\affiliation{Hetao Institute of Mathematics and Interdisciplinary Sciences, Futian Bonded Area, Shenzhen 518045, China}
\begin{abstract}\paperabs\end{abstract}
\maketitle

\topic{Introduction}
A receiver has a supply of entangled pairs. One qubit of each pair has passed through the same unknown encoder. Later, the same device will encode one new message. The receiver can process all the pairs together and keep every classical outcome. How much quantum memory would let it use ten percent fewer pairs at the same fidelity?

Consider an encoder that spreads one qubit uniformly at random over $4b$ qubits, of which $b$ are lost. To recover the message with mean entanglement fidelity $3/4$, a receiver keeping only classical data needs about $4\times 2^{4b}$ pairs for large $b$. We find that saving just ten percent requires order $b\,2^{2b}$ qubits of memory. With memory of this same order, the receiver can already cut the sample count to order $2^{2b}$.

When is recovery possible in principle? Quantum error correction answers this for a known code and noise process~\cite{kl}. A qubit can be protected even when it shares a code space with a completely mixed subsystem~\cite{kribs}. In studies of scrambling, random encodings illustrate how recovery becomes possible when the lost system carries little information about the message~\cite{hp}. These results leave the receiver with the problem of learning the recovery operation.

Whether classical calibration suffices depends on the task. For a unitary drawn uniformly from a compact group, one can optimally reproduce its action by estimating it and later applying the estimate~\cite{bisio}. A classical record also suffices in some qubit classification problems~\cite{sentis}. For an isometry into a larger space, retaining a quantum state can improve reproduction of the forward action~\cite{yoshida}. With direct queries one can even invert an isometry with heralded success~\cite{inverse} or approximate its adjoint~\cite{adjoint}. Other approaches query a structured scrambler~\cite{leone} or unknown noise acting on a known code~\cite{cheng}.

Here the source supplies the pairs and the receiver cannot query the encoder. Li \emph{et al.} showed that measuring a quantum program before using it to drive an evolution can cost many extra copies, even when the data remain quantum~\cite{li}. Quantum references also help detect leakage from an unknown code~\cite{an}. Our receiver must transfer a logical state and its entanglement to a specified output qubit. Any decoding channel is allowed, so a lower bound for simulating a prescribed evolution would leave open the possibility of a cheaper decoder.

A natural strategy is to measure the pairs to locate the code approximately and keep a few qubits to correct the estimate. We bound the gain from every such division of the record. The cost persists even for codes that can be reversed exactly.

\topic{Calibration, storage, and use}
Let $R$ be a reference qubit and $A$ the part of the encoded system that reaches the receiver. Write $d=\dim A$. The channel $\mathcal N$ from one qubit to $A$ stays fixed throughout the experiment. One calibration example is the state
\begin{equation}
 \tau=(\id_R\otimes\mathcal N)(P^-),\quad
 P^-=\ket{\psi^-}\bra{\psi^-},
\end{equation}
where $\ket{\psi^-}=(\ket{01}-\ket{10})/\sqrt2$ is the singlet and $\id_R$ leaves $R$ untouched. Both $R$ and $A$ are available during calibration. The matrix $\tau$ specifies the channel completely~\cite{choi}. The receiver gets $n$ copies of $\tau$.

The receiver processes $\tau^{\otimes n}$ jointly, producing a classical outcome $c$ and a quantum register $Q$. We allow unlimited classical data. On every outcome, all quantum systems retained until the message arrives must fit in $Q$, of dimension at most $q=2^m$. We count only the memory between stages~\cite{mem}. Related bounds concern exact heralded retrieval of measurements~\cite{turobos} or limited workspace during sequential learning~\cite{chen}. Here training has unrestricted workspace. Every decoding attempt counts.

For the test, the source sends half of a fresh singlet through $\mathcal N$ and keeps its reference. Using $c$, the receiver chooses a quantum channel that takes $Q$ and the new $A$ to an output qubit $O$. The probability that $R$ and $O$ pass the singlet test, averaged over all internal outcomes, is the entanglement fidelity~\cite{schumacher}. Perfect recovery scores one. An output independent of $R$ scores $1/4$ because $R$ is maximally mixed. Even for $m=0$ the receiver can act coherently on the message.

\topic{Two ways to hide a qubit}
In the erasure model the channel acts on an input density matrix $X$ as
\begin{equation}
 \mathcal N_V(X)=\tr_E VXV^\dagger ,
\end{equation}
where $V:\C^2\to A\otimes E$ is an isometry, $V^\dagger V=I_2$. We draw its two orthonormal columns uniformly once (Haar measure), as in the opening example. Tracing out $E$ discards the lost system of dimension $e$. We maximize the fidelity averaged over $V$.

The second model keeps the logical qubit intact. Its channel is
\begin{equation}
 \mathcal N_W(X)=W(X\otimes I_e/e)W^\dagger ,
 \label{eq:perfect}
\end{equation}
where $W:\C^2\otimes\C^e\to A$ is any isometry, $d\ge2e$. Here $I_e/e$ describes a maximally mixed partner with $e$ states. Knowing $W$, one can undo it on its image and discard the partner, recovering the input exactly. We maximize the minimum fidelity over all $W$. This minimax value equals the optimal Haar average over $W$. Applying one common random unitary to every $A$, including the message, turns each fixed $W$ into a Haar draw. The receiver need only save the rotation classically.

\questionhead{How many pairs must the receiver collect?}
Let $F(n,m)$ denote the optimum in the chosen model. Define
\begin{equation}
 m_*=e^2\lb(d/e),\qquad
 F_0(n)=\frac{n+de/2}{n+2de}.
\end{equation}
For $d/e\to\infty$, even with $e$ fixed, we find
\begin{equation}
 \sup_{n\ge0}|F(n,m)-F_0(n)|\to0
 \quad\text{if }m=o(m_*).
 \label{eq:curve}
\end{equation}
Uniformity lets us take $n$ growing with dimension. For instance, $F_0(de)=1/2$, the largest singlet overlap of a separable state. A fixed ratio $n/(de)>1$ therefore suffices to certify entanglement at large $d/e$.

\begin{figure}[t]
\centering
\begin{tikzpicture}[x=1cm,y=1cm,font=\sffamily\footnotesize]
\begin{scope}[x=.765cm,y=3.88cm]
\foreach \y/\k in {.25/{0.25},.5/{0.50},.75/{0.75},1/{1}}{
 \draw[faint] (0,\y)--(6.05,\y);
 \draw[ink] (0,\y)--++(-.078,0) node[left,inner sep=2pt] {\k};}
\draw[ink] (0,1.01)--(0,.25)--(6.05,.25);
\foreach \x in {0,1,2,3,4,5,6}
 \draw[ink] (\x,.25)--++(0,-.015) node[below,inner sep=2pt]{\x};
\draw[ink,densely dotted] (1,.25)--(1,.5)--(0,.5) (4,.25)--(4,.75);
\draw[rust,dashed,line width=.8pt] (0,.75)--(6.05,.75);
\draw[blueink,line width=1.25pt] plot[domain=0:6,samples=100] (\x,{(\x+.5)/(\x+2)});
\fill[blueink] (1,.5) circle(1.7pt);
\fill[rust] (4,.75) circle(1.8pt);
\draw[ink,thin] (3.41,.689) rectangle (4.23,.805);
\node[rotate=90] at (-1.14,.63) {Entanglement fidelity};
\node at (3,.09) {Pairs in units of $de$};
\node[text=rust] at (1.38,.822) {Target $3/4$};
\node[text=blueink] at (2.85,.47) {$F_0(n)$};
\draw[blueink,thin] (2.85,.515)--(2.33,.644);
\end{scope}
\begin{scope}[shift={(5.07,.97)}]
\draw[ink,thin] (0,0) rectangle (2.12,2.94);
\node at (1.06,2.66){Near the target};
\draw[rust,dashed,line width=.8pt] (.09,2.05)--(2.03,2.05);
\draw[blueink,line width=1.25pt] plot[domain=3.43:4.11,samples=40] ({.15+2.65*(\x-3.43)},{2.05+63*((\x+.5)/(\x+2)-.75)});
\draw[ink,densely dotted] (.6005,.39)--(.6005,.925) (1.6605,.39)--(1.6605,2.05);
\fill[blueink] (.6005,.925) circle(1.8pt);
\fill[rust] (1.6605,2.05) circle(1.8pt);
\node[blueink,anchor=west,inner sep=0pt] at (.8,.93){0.732};
\node[rust] at (.68,2.28){0.750};
\node at (.6005,.21){3.6};
\node at (1.6605,.21){4};
\end{scope}
\end{tikzpicture}
\caption{Limiting fidelity versus $n/(de)$ for $m=o(m_*)$ as $d/e\to\infty$. The solid curve applies to both models. The detail at right shows how a ten percent saving opens a gap of $1/56$ below the target (dashed).}
\label{fig:curve}
\end{figure}
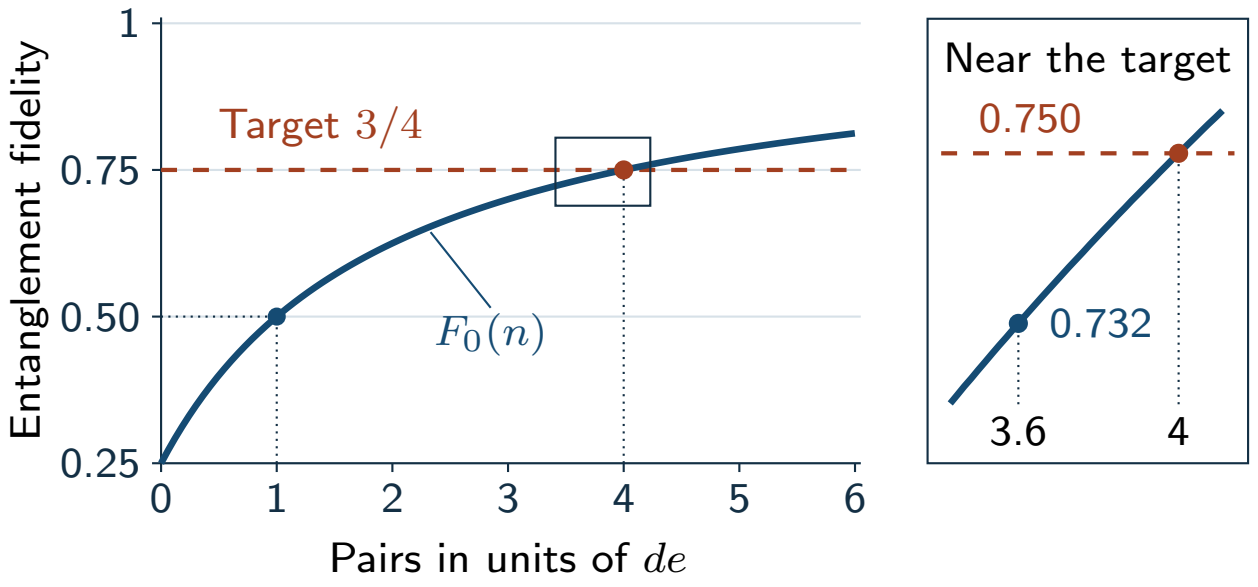

For a fixed target $1/4<f<1$, solving $F_0(n)=f$ gives the leading minimum sample count at $m=o(m_*)$,
\begin{equation}
 n_f=\left(\frac{2(f-1/4)}{1-f}+o(1)\right)de.
 \label{eq:nf}
\end{equation}
At $f=3/4$ the leading cost is $4de$ pairs. Ten percent fewer give $F_0(3.6de)=41/56\simeq0.732$ (Fig.~\ref{fig:curve}). The gap $1/56$ cannot be closed by a correction that vanishes uniformly in $n$. For any fixed $f$, saving a fixed fraction of the classical minimum likewise requires $m=\Omega(m_*)$. Otherwise some subsequence would have $m/m_*\to0$, contradicting Eq.~\eqref{eq:nf}.

Conversely, $O_f(m_*)$ qubits suffice with $O_f(e^2)$ pairs. Even unlimited storage requires $\Omega_f(e^2)$ pairs. Subscripts allow constants to depend on $f$. In the opening example $d=2^{3b}$ and $e=2^b$, giving $m_*=2b\,2^{2b}$.

For reversible codes the same result controls transmission of arbitrary inputs. Let $\mathcal L_W$ be the recovered channel averaged over the learner's outcomes. The half diamond norm measures the largest trace distance between actual and ideal outputs, including an external reference. At finite dimensions,
\begin{equation}
 \inf_{\rm learners}\sup_W\tfrac12\|\mathcal L_W-\id\|_\diamond
 =1-F(n,m).
 \label{eq:diamond}
\end{equation}
The singlet test lower bounds this error. For equality, first randomize $W$ as above, then average over the four logical Pauli rotations using only the training references and $O$. The resulting channel applies a random Pauli error. Every nonidentity Pauli takes the singlet to an orthogonal state, so the singlet detects the full error probability (Sec.~SVII of the Supplemental Material~\cite{sm}).

\topic{How a quantum record decodes}
The key is to use the pairs themselves to exchange the hidden qubit with the output. Prepare $O$ in the maximally mixed state. Regard the calibration density matrix $\tau$ as a Hamiltonian on $OA$ by identifying its reference slot with $O$. For Eq.~\eqref{eq:perfect}, $e\tau$ projects onto the singlet of $O$ and the hidden qubit, with the partner free. Consequently
\begin{equation}
 \exp(-i\pi e\tau)=I-2e\tau .
\end{equation}
On the code this evolution flips the sign of the antisymmetric state and leaves the three symmetric states unchanged. That is exactly the swap of $O$ with the hidden qubit. The message emerges in $O$ without identifying $W$.

How can the receiver generate this evolution without knowing $\tau$? Each of $k$ stored pairs interacts weakly with $OA$ through a partial swap of angle $\pi e/k$. Discarding that pair produces the desired evolution to first order in the angle. The accumulated error is $O(e^2/k)$ by density matrix exponentiation~\cite{lloyd,kimmel,go}. For Haar erasure the ideal evolution itself incurs only $O(e/d)$ mean infidelity. The reason is that the joint reference and environment have a nearly flat spectrum on average, so the encoding is close to a reversible subsystem embedding (Sec.~SIV~\cite{sm}).

The pairs can be compressed. Write $D=2d$ for the dimension of one pair. Permutation symmetry splits $\tau^{\otimes k}$ into blocks with a classical label, a quantum state, and a maximally mixed factor that can be recreated later~\cite{schur,yang}. The quantum factor occupies at most $\binom{D^2+k-1}{k}^{1/2}$ dimensions. For $k=\lceil C_f e^2\rceil$ and $C_f$ sufficiently large, the base-two logarithm of this dimension is $O_f(e^2\lb(d/e))$.

\questionhead{What do the examples predict about one more pair?}
We now bound all receivers, including those with unlimited classical records. Let $M_j=\E\tau^{\otimes j}$ be the state of $j$ pairs averaged over one common encoder. Every protocol followed by the singlet check defines a measurement on $M_{n+1}$. Only the final check uses the last reference.

Approximating one pair at a time could accumulate a large error over $n$ pairs. Instead we keep the training state $M_n$ exact. Let $J$ be the sum of the $n$ swaps that exchange a whole training pair with the test pair. Set $K=De=2de$ and $P=M_n^{1/2}\otimes I_D$. Our comparison state is
\begin{equation}
 S=P\frac{eI+J}{K+n}P .
 \label{eq:add}
\end{equation}
The term proportional to $eI$ gives an independent, maximally mixed test pair. The swaps carry the correlations. Tracing out the test gives $M_n$ since each swap contributes the identity. The ordering matters because $P$ need not commute with $J$.

Write $(r,L)=(2,de)$ for erasure and $(2e,d)$ for the reversible code. These are the two dimensions across $R|AE$ or $RE|A$, respectively. For $W$ the auxiliary $E$ purifies the mixed partner. We obtain
\begin{equation}
 \tfrac12\|M_{n+1}-S\|_1
 \le\frac{\sqrt n}{L+n/r}\le\tfrac12\sqrt{r/L}.
 \label{eq:cost}
\end{equation}
This bounds the change in every success probability, uniformly in the number of examples.

For intuition, replace the $r$ orthonormal columns of the isometry by independent Gaussian columns. Pairing Gaussian entries with their conjugates gives a sum over permutations. The last pair either starts a new cycle, leaving $e$ choices of environment index, or follows one of the $n$ earlier pairs, giving a swap. Restoring orthonormality modifies this rule (Sec.~SI~\cite{collins,sm}), giving
\begin{equation}
 S=T M_{n+1}T,\qquad T=\sqrt{\frac{L+J_Z}{L+n/r}} .
\end{equation}
Here $J_Z$ exchanges only the $Z$ part of the pairs, with $Z=R$ for erasure and $Z=A$ for the reversible code. For each encoder that marginal has $r$ equal nonzero eigenvalues. A swap then has mean $1/r$ and the product of two distinct swaps has mean $1/r^2$. Hence $J_Z$ has variance $n(1-r^{-2})$. Applying $T$ to a purification changes its vector by at most the standard deviation of $J_Z$ divided by $L+n/r$ (use $|\sqrt x-1|\le|x-1|$ for $x\ge0$), yielding Eq.~\eqref{eq:cost}.

Relative to $M_n\otimes I_D/D$, only fluctuations of $J$ around its mean contribute. Its variance there is at most $n+2n^2/K$. Cauchy--Schwarz then bounds the gain in $S$ over $1/4$ by $O(\sqrt n/e)$ for $n\le K$ (Sec.~SII~\cite{sm}). This gives the sample lower bound even with unlimited memory.

\topic{Why the classical curve has this shape}
Let $E_c$ be the positive measurement operator for a classical outcome $c$. After that outcome, the swaps in Eq.~\eqref{eq:add} contribute the sum of the one-pair reductions of $M_n^{1/2}E_cM_n^{1/2}$, divided by $K+n$. Each reduction is positive. Summed over outcomes, their total weight is $n/(K+n)$ and their score per unit weight is at most one. The remaining weight $K/(K+n)$ scores $1/4$, giving the upper bound $F_0(n)$.

To approach the bound, use the square-root measurement~\cite{pgm}. The outcome is a candidate pair state $\hat\tau$. The measurement density with respect to the prior on pair states is
\begin{equation}
 E_{\hat\tau}=M_n^{-1/2}\hat\tau^{\otimes n}M_n^{-1/2} .
\end{equation}
The inverse acts on the support of $M_n$. The two inverse factors cancel the square roots above, leaving $\hat\tau^{\otimes n}$. Thus every one-pair reduction is the same candidate. Conditioned on the outcome, the test state in $S$ is exactly
\begin{equation}
 \frac{K}{K+n}\frac{I_D}{D}+\frac{n}{K+n}\hat\tau .
 \label{eq:posterior}
\end{equation}
Use the recorded $\hat\tau$ as the Hamiltonian in the swap protocol. On the second component recovery is perfect for the reversible model and has mean error $O(e/d)$ for erasure. The first component always scores $1/4$. Equation~\eqref{eq:cost} carries this average back to the actual experiment.

\questionhead{What can a small register add?}
A classical record leaves only positive reductions. A quantum register can preserve negative spectral weight from the antisymmetric sector of a swap. We bound its advantage by allowing any test on the register and test pair. The positive spectral projector maximizes the swap contribution but can violate the partial-trace condition for a decoder (Secs.~SII and SVII~\cite{sm}).

Refine each classical outcome until it corresponds to one linear map $C$ from the training space into $Q$. This gives the receiver extra information for free. Put $B=CM_n^{1/2}$ and define
\begin{equation}
 J_B=(B\otimes I)J(B^\dagger\otimes I),\qquad
 \Lambda^2=\frac{\ln(2q)}{\ln(D/e)} .
\end{equation}
Here $\ln$ is the natural logarithm. The swap contribution is $J_B/(K+n)$, with $\tr J_B=nw_B$ and outcome weight $w_B=\|B\|_F^2$ (squared Frobenius norm). For every branch and cutoff $a\ge1$, Sec.~SIII~\cite{sm} proves
\begin{equation}
 \|J_B\|_1\le\|B\|_F^2
 \left[n+C_0\left(\frac{n}{a}+aD\Lambda\right)\right]
 \label{eq:branch}
\end{equation}
with a universal constant $C_0$. The trace norm on the left sums absolute eigenvalues. The excess of the positive weight over the trace is exactly $(\|J_B\|_1-nw_B)/2$. Since $\sum_B w_B=1$, even arbitrarily many classical outcomes give a total gain in $S$ of at most a constant times $1/a+a\Lambda/e$. For $m=o(m_*)$, $\Lambda/e\to0$. Choosing $a=\sqrt{e/\Lambda}$ and using Eq.~\eqref{eq:cost} proves Eq.~\eqref{eq:curve}.

Two features of the proof fix the scale. First, the coefficient of $n$ must be one to recover the classical curve. For a $D$ by $e$ standard complex Gaussian matrix $X$, normalize $X^{\otimes n}$ by its second moment and apply $B$. The resulting degree-$n$ matrix polynomial $U(X)$ satisfies
\begin{equation}
 J_B=\E\!\left[U(X)U(X)^\dagger\otimes(XX^\dagger-eI)\right].
\end{equation}
Test this identity against a Hermitian contraction. After bounding its register expectation by a largest eigenvalue, the training weight is $\|U(X)\|_F^2$. In the centered factor replace $X$ by $X\sin\theta+Y\cos\theta$, with $Y$ an independent copy, and vary $\theta$ from $0$ to $\pi/2$. Gaussian integration by parts gives a leading bound equal to the mean squared gradient of $U$, times $2\sin\theta\cos\theta$. The gradient average is $nw_B$ by homogeneity and the angular weight integrates to one.

Second, the remainder determines how many qubits matter. After a singular-value cutoff at scale $a$, it involves a Gaussian sum $\sum_i g_i A_i$ of matrices on $Q$, with independent standard Gaussian coefficients $g_i$. In the variance $\sum_i A_i^\dagger A_i$ a free index takes $D$ values, while in $\sum_i A_i A_i^\dagger$ it takes only $e$. Interpolating between the two in successive trace moments produces the denominator $\ln(D/e)$ in $\Lambda^2$. This is the source of the logarithm in $m_*$.

\topic{A typical encoder}
Let $f_{\mathcal L}(U)$ be the score of a preselected learner $\mathcal L$ on encoder $U$, averaged over internal outcomes. For either Haar draw $U=V$ or $W$ and fixed $\eps>0$, constants $c_\eps,C_\eps>0$ exist such that, for all sufficiently large $d/e$,
\begin{equation}
 \sup_{n,\,\mathcal L:\,m\le c_\eps m_*}
 \Pr_U\{f_{\mathcal L}(U)>F_0(n)+\eps\}
 \le C_\eps\,r/L .
 \label{eq:typical}
\end{equation}
The exceptional fraction is $O_\eps(1/(de))$ for erasure and $O_\eps(e/d)$ for the reversible family. The learner is fixed before the draw. At $m=o(m_*)$, a learner attaining the mean curve also attains it in probability.

The proof uses extra pairs as a check during calibration. Their references are available, but trying the decoder could consume the quantum record. Instead, the receiver applies a smooth threshold to the average of the singlet test operators on the same register and fresh pairs. This preferentially retains records that would score well. Equation~\eqref{eq:branch} bounds the gain on the retained outcomes in proportion to their probability. Comparing purifications then gives the stated rate (Sec.~SVI~\cite{sm}).

\topic{One and two examples}
At finite size the square-root measurement can be suboptimal. For reversible codes let $F_{\rm cl}$ and $F_{\rm coh}$ be the optima with classical and unrestricted records. Set $h=2de(1-d^{-2})$ and $\alpha=(d-2)/(2d)$. For one pair (Sec.~SVII~\cite{sm}),
\begin{align}
 F_{\rm cl}(1)&=\tfrac14+\frac{1+2\sqrt{1+\alpha^2}}{4h},
 \quad F_{\rm coh}(1)=\frac{e+1}{4e}.
 \label{eq:one}
\end{align}
The square-root measurement gives $1/4+3/(4h)$. For $d>2$ a measurement built from a partially entangled state does strictly better. The coherent decoder measures whether the two accessible outputs are symmetric or antisymmetric and rotates the training reference accordingly. For $d\ge3$, attaining $F_{\rm coh}(1)$ exactly forces almost every nonzero refined training map to be proportional to an isometry. Thus memory must accommodate the entire $2d$-dimensional pair. At $d=2,e=1$ a classical record already attains the optimum.

For any $n$, $F_{\rm coh}(n)$ is independent of $d$ at fixed $e$. A joint Schur transform groups the accessible outputs, including the message, by permutation symmetry. Within each sector only a maximally mixed factor depends on $d$. Solving the remaining spin problem (Sec.~SVIII~\cite{sm}) gives
\begin{equation}
 F_{\rm coh}(2)=\frac{e^2-1}{4e^2}+
 \frac{(7+2\sqrt3)(e+1)}{32e^2}.
 \label{eq:two}
\end{equation}
For $e=2$, a second pair thus raises the optimum from $0.375$ to $0.433$ for every $d\ge4$.

\topic{Dependence on scrambling}
Does the surviving information determine the learning cost? Put $d=2^u$, $e=2^v$ and append $u+v-1$ clean qubits to the input. Replace the Haar unitary by a uniform Clifford unitary, which maps Pauli operators to Pauli operators under conjugation. The ensembles agree through second moments~\cite{webb}. In both, the mean mutual information $\E I(R:A)$ approaches two bits, the maximum for a qubit. Here $I(R:A)=S(R)+S(A)-S(RA)$ counts correlations in terms of the von Neumann entropy $S$. Yet a classical record now suffices with $O_f(u+1)$ examples. Differences of Bell measurement outcomes identify the surviving Pauli constraints, and fresh pairs determine their signs (Sec.~SV~\cite{montanaro,gnw,sm}).

The receiver probes $M_{n+1}$, so agreement at low orders can coexist with exponentially different sample costs.

\topic{Conclusion}
Even for a perfectly reversible code, a register of $o(m_*)$ qubits cannot close the gap in Fig.~\ref{fig:curve}. With order $m_*$ qubits the stored pairs can drive the exchange themselves. Thus, at fixed fidelity, saving ten percent of the pairs costs as much memory, up to constants, as attaining the optimal $e^2$ sample scaling. This argument leaves open the optimal curve at fixed positive $m/m_*$. Its additive error need not resolve a vanishing infidelity.

\topic{Acknowledgments}
Z.Y. is supported by
 funds from the UCAS program of Special Research Assistant, and partly supported by NSFC Grant
No. 12175237.

\topic{AI Use Disclosure}
OpenAI ChatGPT 6.3 assisted with literature review, manuscript preparation, figure code, numerical checks.

\ifwithsupp
\clearpage
\onecolumngrid
\setcounter{secnumdepth}{2}
\setcounter{equation}{0}
\setcounter{section}{0}
\setcounter{subsection}{0}
\setcounter{figure}{0}
\renewcommand{\theequation}{S\arabic{equation}}
\renewcommand{\thesection}{S\Roman{section}}
\renewcommand{\thesubsection}{\thesection.\Alph{subsection}}
\def\theHequation{SM.\arabic{equation}}
\def\theHsection{SM.\arabic{section}}
\def\theHsubsection{SM.\arabic{section}.\arabic{subsection}}
\setlength{\parskip}{0pt}
\setlength{\parindent}{12pt}
\newcommand{\stephead}[1]{\par\smallskip\noindent\textit{#1.}\enspace}
\begin{center}
{\large\bfseries Supplemental Material\par}
\vspace{3pt}{\large\papername\par}
\end{center}

\noindent
Sections SI--SIV establish Eq.~\eqref{eq:curve} of the Letter. Sections SV--SVIII cover Clifford codes, typical encoders and finite samples. Write $\tau$ for a reference--output pair, $M_j=\E\tau^{\otimes j}$ for its moment under one common Haar encoder, and $M_0=1$. Put $D=2d$, $K=De$, $q=2^m$ and $d\ge2e$. Inverses act on supports. Norms $\|\cdot\|_1,\|\cdot\|_F,\|\cdot\|$ are trace, Frobenius and operator norms. The symbol $\lesssim$ hides a universal constant.

\section{Adding one test pair}

\stephead{Haar moments}
Purify the mixed partner in the reversible model using $E$. In either model the pure pair, including $E$, has the form $r^{-1/2}\sum_i |i\rangle_X U|i\rangle_Y$, up to a fixed basis change, for a Haar isometry $U$ from $r$ to $L$ dimensions. For erasure $(X,Y,r,L)=(R,AE,2,de)$ and for reversible codes $(RE,A,2e,d)$. Let $Z$ be the side free of $E$, namely $R$ or $A$, respectively. Thus $rL=K$ and the marginal on $Z$ is flat of rank $r$.

Replace $U$ by a matrix of independent circular complex Gaussians of variance $1/L$ without renormalizing. For a permutation $\pi$ with $c(\pi)$ cycles, let $\pi_B$ act on the $B$ slots. The reduced Gaussian moment obeys
\begin{equation}
 G_j=K^{-j}\sum_{\pi\in S_j}e^{c(\pi)}\pi_{RA}=H_j M_j=M_j H_j,\qquad
 H_j=\sum_{\pi\in S_j} L^{c(\pi)-j}\pi_Z .
 \label{vs:gauss}
\end{equation}
Wick pairing leaves one free environment index per cycle. To see the second equality, use the Gaussian polar decomposition into an independent Haar isometry and a positive factor. Transpose the latter onto $X$. The Haar pure moment commutes with tensor powers of unitaries on $X$ by right invariance, hence with tensor powers of positive matrices by continuation of diagonal phases. Averaging the squared factor gives the sum defining $H_j$ on $X$ by Wick pairing~\cite{collins}. On a tensor power of the same vector, $\pi_X$ acts as $\pi_Y^{-1}$, so the inversion-invariant sum can be placed on $Z$ before tracing $E$. Taking adjoints gives the reverse order. As $H_j=\E(G^\dagger G)^{\otimes j}$ for a Gaussian matrix $G$ of size $L$ by $\dim Z\le L$ and variance $1/L$, it is invertible even for $j>L$. Thus $G_j,M_j$ have identical support.

\stephead{Order of the factors}
Let $J$ sum the swaps of the test with each training pair and $J_Z$ swap only their $Z$ slots. Inserting the last slot into a cycle or starting a new cycle gives, with test identities suppressed,
\begin{equation}
 G_{n+1}=G_n(eI+J)/K,\qquad H_{n+1}=H_n(I+J_Z/L).
 \label{vs:insert}
\end{equation}
Each product commutes internally since training permutations reorder the corresponding swaps. Sandwich $KG_{n+1}/(K+n)$ by $H_n^{-1/2}$. Splitting $G_n$ symmetrically around $eI+J$ or $H_{n+1}$ around $M_{n+1}$ gives, respectively,
\begin{equation}
 S=M_n^{1/2}\frac{eI+J}{K+n}M_n^{1/2}=T M_{n+1}T,\qquad
 T=\left(\frac{L+J_Z}{L+n/r}\right)^{1/2}.
\end{equation}
In particular $H_n^{-1/2}G_n^{1/2}=M_n^{1/2}$ on the joint support. We never commute $M_n$ through $J$. Since $\tr_{\rm test}J=nI$, $S$ has marginal $M_n$. In $M_{n+1}$ the mean and variance of $J_Z$ are $n/r$ and $n(1-r^{-2})$, by the swap and three-cycle traces of the flat marginal. Thus for a purification $\psi$ of $M_{n+1}$, $T\psi$ is normalized and
\begin{equation}
 \tfrac12\|M_{n+1}-S\|_1\le\|(T-I)\psi\|\le\|(T^2-I)\psi\|
 =\frac{\sqrt{n(1-r^{-2})}}{L+n/r}=:\delta_n\le\tfrac12\sqrt{r/L}.
 \label{vs:delta}
\end{equation}

\section{From the comparison to the memory bound}

\stephead{Classical storage}
For a training effect $E_c$ put $B_c=M_n^{1/2}E_cM_n^{1/2}$. The unnormalized test state in $S$ is $[e\,\tr(B_c)I_D+\sum_i(B_c)_i]/(K+n)$, since contracting a swap gives the one-pair reduction without transposition. The first term scores $1/4$ after normalization. Each reduction scores at most one. The square-root measurement of the Letter integrates to the support projection of $M_n$ and can be completed by its complement. Almost every candidate $\hat\tau^{\otimes n}$ lies on that support by positivity, so $B_c=\hat\tau^{\otimes n}$ as a density relative to the prior. The label retains this prior, including at $n=0$. With the readout of Sec.~SIV, whose mean error $\epsilon_{\rm rec}$ is zero for reversible codes and $O(e/d)$ otherwise, we get
\begin{equation}
 F_0(n)-\delta_n-\frac{n\epsilon_{\rm rec}}{K+n}\le F(n,0)\le F_0(n)+\delta_n,\qquad
 F_0(n)=\frac{K/4+n}{K+n}.
\end{equation}

\stephead{Quantum storage}
Reveal the Kraus index of every outcome, which can only help. For continuous outcomes take the Choi density relative to its trace measure and use columns of its positive square root as vectorized Kraus operators. For each map $C$ put $B=CM_n^{1/2}$ and $w_B=\|B\|_F^2$, so $\sum_B w_B=1$ with integrals understood. The unnormalized register and test state is $[eBB^\dagger\otimes I_D+J_B]/(K+n)$, where $J_B=(B\otimes I_D)J(B^\dagger\otimes I_D)$ has trace $nw_B$. Section SIII proves, for $a\ge1$,
\begin{equation}
 \|J_B\|_1\le w_B[n+C_0(n/a+aD\Lambda)],\qquad
 \Lambda^2=\ln(2q)/\ln(D/e).
 \label{as:exchange}
\end{equation}
The independent term scores $1/4$ after normalization. The positive weight $(\|J_B\|_1+nw_B)/2$ bounds any effect on $J_B$. It need not be attainable. At $n=1$, $B=I_D/\sqrt D$ gives $J_B={\rm SWAP}/D$. Its positive projector has test-reference trace $I+I_{R_1}\otimes S_A/2$, violating Eq.~\eqref{eq:choi}, where $S_A$ swaps the accessible slots. Summing the bound gives
\begin{equation}
 F(n,m)\le F_0(n)+\delta_n+\frac{C_0(n/a+aD\Lambda)}{2(K+n)} .
\end{equation}
For $\Lambda\le e$ choose $a=\sqrt{e/\Lambda}$. The last term is at most $(C_0/2)\sqrt{\Lambda/e}$, vanishing uniformly for $m=o(m_*)$. Discarding extra samples is allowed, so inversion of the strictly increasing limiting curve gives Eq.~\eqref{eq:nf}.

\stephead{Unlimited storage}
The independent state $B_0=M_n\otimes I_D/D$ scores $1/4$. Swap traces give $\tr B_0J=n/D$ and $\tr B_0J^2=n+n(n-1)\E\tr\tau^2/D\le n+2n^2/K$ by Sec.~SIV. Apply Schatten Cauchy--Schwarz to $S-B_0=B_0^{1/2}(DJ-nI)B_0^{1/2}/(K+n)$. Thus $F(n,m)-1/4\le\delta_n+D\sqrt{n+2n^2/K}/[2(K+n)]$, forcing $n=\Omega_f(e^2)$ for fixed $f>1/4$.

\section{Proof of the compressed swap estimate}

\stephead{Gaussian representation}
Normalize a nonzero branch to $w_B=1$. For a standard complex Gaussian $D$ by $e$ matrix $X$, put $W_j=\E(XX^\dagger)^{\otimes j}=K^jG_j$, $U(X)=BW_n^{-1/2}X^{\otimes n}$ and $p(X)=\|U(X)\|_F^2$. As $B$ vanishes off the support of $W_n$, $\E p=1$. Sandwiching $W_{n+1}=W_n(eI+J)$ on the training slots by $BW_n^{-1/2}$ and its adjoint gives $J_B=\E[UU^\dagger\otimes(XX^\dagger-eI_D)]$ after subtraction of the independent term.

For a Hermitian contraction $H=\sum H_{ij}\otimes|i\rangle\langle j|$ on register and test define $\mathcal H(Z)=\sum H_{ij}Z_{ji}$. Taking matrix elements between register unit vectors gives $\|\mathcal H(Z)\|\le\|Z\|_1$. By trace duality it suffices to bound
\begin{equation}
 \tr HJ_B\le\E p(X)\varphi(X),\qquad
 \varphi(S)=\lambda_{\max}\mathcal H(SS^\dagger-eI_D).
 \label{as:weighted}
\end{equation}

\stephead{Two variances}
For an independent copy $Y$ of $X$ and fixed $D$ by $e$ matrix $T$, we claim
\begin{equation}
 \E\|\mathcal H(YT^\dagger)\|\lesssim\sqrt D\,\Lambda\|T\|.
 \label{as:variance}
\end{equation}
Write $Z=\mathcal H(YT^\dagger)=\sum_l g_l A_l$ with $l=(j,\mu)$, $g_l=Y_{j\mu}$ and $A_l=\sum_i\overline{T_{i\mu}}H_{ij}$. Then
\[
 \sum_l A_l^\dagger A_l\preceq V_1 I,\quad V_1=D\|T\|^2,\qquad
 \sum_l A_l A_l^\dagger\preceq V_2 I,\quad V_2=e\|T\|^2.
\]
The first sum traces $H^\dagger(I\otimes TT^\dagger)H$ over the test. The second contracts $HH^\dagger$ against each column of $T$. If $\Lambda^2<1/2$, use $\E\|Z\|_F\le\sqrt{qV_2}$ and $qe/D\le\tfrac12\sqrt{e/D}\lesssim\Lambda^2$.

Otherwise set $P=Z^\dagger Z$, $Q'=ZZ^\dagger$. Gaussian integration by parts on the first $Z^\dagger$ differentiates each $Z$ in $ZP^{b-1}$, yielding for $b\ge2$
\begin{equation}
 \E\tr P^b=\sum_{j=0}^{b-1}\E\tr\sum_l A_l^\dagger (Q')^j A_l P^{b-1-j}
 \le V_1\left(1+\frac{b-1}{\ln(D/e)}\right)\E\tr P^{b-1}.
\end{equation}
Indeed, in eigenbases of $Q',P$ the trace sum at $j$ is $\sum_{ik}w_{ik}u_i^j v_k^{b-1-j}$ with their eigenvalues $u_i,v_k$ and common weights $w_{ik}=\sum_l|(A_l)_{ik}|^2$. Since $P,Q'$ have the same spectrum, the endpoints are bounded by $V_1\tr P^{b-1}$ and $V_2\tr P^{b-1}$. H\"older interpolation gives the factor $(e/D)^{j/(b-1)}$ relative to the first bound. Summing the decreasing factors costs at most the first term plus the integral. Starting at $\E\tr P\le qV_1$ and taking the $2b$-th root at $b=\lceil\ln(2q)\rceil$ proves Eq.~\eqref{as:variance}.

By Jensen, $\E\varphi(Y)\le\E\|\mathcal H(YY^\dagger-XX^\dagger)\|$. Rotating to the independent normalized sum and difference turns the argument into $Y'X'^\dagger+X'Y'^\dagger$. Equation~\eqref{as:variance} gives $\E\varphi(Y)\lesssim D\Lambda$, using $\E\|X'\|\lesssim\sqrt D$ by the Gaussian tail on $1/4$-nets of both unit spheres (at most $9^{2(D+e)}$ pairs, norm loss at most two).

\stephead{Cost of weighting by the branch}
Use complex derivatives $\zeta_{i\mu}=\partial_{X_{i\mu}}p$ and set $E_X=\sum_{i\mu}\|\partial_{X_{i\mu}}U\|_F^2$. Since $U$ is holomorphic, Cauchy--Schwarz and the Gram matrix of the derivatives give
\begin{equation}
 \|\zeta\|_F^2\le p E_X,\qquad
 (\bar\partial_{j\nu}\zeta_{i\mu})_{i\mu,j\nu}\succeq0,\qquad
 \sum_{i\mu}\bar\partial_{i\mu}\zeta_{i\mu}=E_X,\qquad
 \E E_X=n .
\end{equation}
For the last identity expand each entry of $U$ in orthogonal Gaussian monomials $X^\gamma$ of squared norm $\gamma!$. Summing the derivative norms multiplies each term by $|\gamma|=n$.

Replace $\varphi(S)$ by $\varphi_\beta(S)=\beta^{-1}\ln\tr\exp[\beta\mathcal H(SS^\dagger-eI_D)]$ with uniform error at most $(\ln q)/\beta$ for $\beta>0$. Let $\xi(S)$ be the exponential divided by its trace. Then $h_{ij}=\tr\xi(S)H_{ij}$ defines a Hermitian contraction $h$, and $\bar\partial_{S_{i\mu}}\varphi_\beta=\sum_j h_{ij}S_{j\mu}$.
Put $t=\sin\theta$, $s=\cos\theta$, $S=tX+sY$, $T'=sX-tY$ and $G(\theta)=\E p(X)\varphi_\beta(S)$. The rotated pair $S,T'$ is independent and standard. At fixed $S,T'$ the derivative of $X=tS+sT'$ is $Y$. Returning to the original variables and using $\E[Y_{i\mu}f]=\E[\partial_{\overline{Y}_{i\mu}}f]$ at fixed $X$ gives
\begin{equation}
 G'=2\operatorname{Re}\E\sum_{i\mu} \zeta_{i\mu}Y_{i\mu}\varphi_\beta(S)
 =2s\operatorname{Re}\E\sum_{ij\mu}\zeta_{i\mu}h_{ij}S_{j\mu}.
\end{equation}
Use $sS=Y+tT'$. In the $T'$ term integrate by parts at fixed $S$. Since $X=tS+sT'$, the derivative with respect to $\overline{T'}_{j\mu}$ acts only on $\zeta(X)$ and contributes $s\bar\partial_{j\mu}\zeta_{i\mu}$. The other term uses $(Y\overline\zeta^{\,\dagger})_{ji}=\sum_\mu Y_{j\mu}\zeta_{i\mu}$. We obtain
\begin{equation}
 G'=2ts\operatorname{Re}\E\sum_{ij\mu}h_{ij}\bar\partial_{j\mu}\zeta_{i\mu}
    +2\operatorname{Re}\E\tr\xi(S)\mathcal H(Y\overline\zeta^{\,\dagger}).
\end{equation}
Pointwise the positive Hessian has trace $E_X$, so its contraction with $h^{\mathsf T}\otimes I_e$ has absolute value at most $E_X$. Averaging bounds the first term by $2tsn$ in magnitude on $[0,\pi/2]$. Bound the second by $2\E\|\mathcal H(Y\overline\zeta^{\,\dagger})\|$ before conditioning on $X$, since $\xi(S)$ can depend on $Y$.

At fixed $X$, split $\overline\zeta=T_{\le}+T_>$ by singular values at $a\sqrt D\,p$ with the free cutoff $a\ge1$. Equation~\eqref{as:variance} bounds the low part by $O(aD\Lambda p)$. For $p>0$ the high part has $\|T_>\|_1\le\|\zeta\|_F^2/(a\sqrt D\,p)\le E_X/(a\sqrt D)$. Both parts vanish if $p=0$. Expanding in singular vectors and using $\E_Y\|Yz\|\le\sqrt D$ for each fixed unit vector $z$ gives
\begin{equation}
 \E_Y\|\mathcal H(YT_>^\dagger)\|\le\E_Y\|YT_>^\dagger\|_1
 \le\sqrt D\,\|T_>\|_1\le E_X/a .
\end{equation}
All derivatives at fixed $\beta$ have at most polynomial growth, so these integrations by parts are justified. Since $\int_0^{\pi/2}2\sin\theta\cos\theta\,d\theta=1$, we obtain
\begin{equation}
 G(\pi/2)\le G(0)+n+C(n/a+aD\Lambda).
\end{equation}
At zero the variables are independent and $\E p=1$. Letting $\beta\to\infty$ and using the unweighted bound on $\E\varphi(Y)$ gives Eq.~\eqref{as:exchange} by Eq.~\eqref{as:weighted} and trace duality. Restoring the factor $\|B\|_F^2$ proves the claim for arbitrary branches.

\section{Implementing the decoder}

\stephead{Stability under erasure}
For $v=(I\otimes V)\ket{\psi^-}$ let $\omega=\tr_A|v\rangle\langle v|$ and $u_V=2e\tr\omega^2-1$. Twirling the environment swap under $U(de)$ gives $\alpha I+\beta S_{AE}$ with $(\alpha,\beta)=[e(d^2-1),d(e^2-1)]/[(de)^2-1]$ by tracing against $I,S_{AE}$. Contracting the reference swap gives $\E\tr\omega^2=\alpha/2+\beta$, hence
\begin{equation}
 \E u_V=(2de-1)(e^2-1)/[(de)^2-1]=O(e/d).
\end{equation}
Flatten the $RE|A$ Schmidt coefficients $\sqrt{p_i}$ to $1/\sqrt{2e}$, completing the bases if needed. The resulting $w$ is maximally entangled across this cut and hence a singlet times a purified mixed partner embedded by some $W$ on $A$. Rationalizing the roots gives
\[
 1-|\langle v|w\rangle|^2\le\sum_i(\sqrt{p_i}-1/\sqrt{2e})^2\le u_V .
\]
Put $\sigma=\tr_E|w\rangle\langle w|$. Since $e\sigma$ projects onto its support, $e\tr\sigma\tau_V\ge1-u_V$. Also $e\tr\tau_V^2=e\tr\omega_E^2\le2e\tr\omega^2=1+u_V$ by partial trace. Thus $e\|\tau_V-\sigma\|_F^2\le3u_V$.

Identify the reference slot of $\sigma$ with a maximally mixed output $O$. On the code, evolution under $\sigma$ for time $\pi e$ flips only the logical singlet, exchanging the hidden qubit with $O$. The flat input has $OA$ marginal $(I_O\otimes WW^\dagger)/(4e)$ throughout. For a Hermitian $H$ replacing $\sigma$, Duhamel's formula thus bounds the change in the purified vector by $\pi e\|H-\sigma\|_F/\sqrt{4e}$. The component of $v$ perpendicular to $w$ adds at most $\sqrt{u_V}$ to the failure amplitude. Squaring gives
\begin{equation}
 1-F_{V,H}\le 2u_V+\frac{\pi^2e}{2}\|H-\sigma\|_F^2 .
 \label{as:readout}
\end{equation}
Choosing $H=\tau_V$ gives mean error $O(e/d)$. For a reversible code $\tau_W=\sigma$ and the exchange is exact.

\stephead{Quantum program}
A partial swap of angle $\theta=\pi e/k$ with one fresh copy of $\tau$ has first-order term $-i\theta[\tau,\cdot]$ after the copy is traced out, also with a spectator by linearity~\cite{lloyd,kimmel,go}. Both generators have norm at most one, so both second derivatives on states have trace norm at most four. Telescoping gives trace distance at most $2k\theta^2$. To store the copies, decompose the permutation commutant as $\bigoplus_i M_{s_i}\otimes I_{t_i}$~\cite{schur,yang}. For $\tau^{\otimes k}$ save the block label classically and the $s_i$ factor coherently, recreating the maximally mixed factor later. Counting symmetric tensors of $k$ matrices gives $\sum_i s_i^2=\binom{D^2+k-1}{k}\le[\exp(1)(1+D^2/k)]^k$. Thus $k=\lceil C_f e^2\rceil$ suffices for large $C_f,d/e$ with $O_f(m_*)$ qubits.

\section{Clifford encodings}

For $d=2^u,e=2^v$ the Clifford two-design property~\cite{webb} preserves $\E u_V$. For either ensemble the purity bound gives $\E[\lb(2e)-S(RE)]\le\lb(1+\E u_V)$. As $I(R:A)=1+S(RE)-S(E)$ for pure $RAE$ and $S(E)\le\lb e$, the mean tends to two bits.

For Clifford encoding the surviving stabilizers on $k=u+1$ qubits give $\tau_V=2^{-k}\sum_{p\in\mathcal S}s_pP_p$ for commuting Hermitian Pauli strings with signs $s_p=\pm1$. By Pauli orthogonality, Bell sampling~\cite{montanaro,gnw} on two copies gives
\[
 \Pr(z)=4^{-k}\sum_{p\in\mathcal S}(-1)^{[z,p]}t_p,\qquad P_p^{\mathsf T}=t_pP_p ,
\]
where $[z,p]$ is one for anticommutation and zero otherwise. The signs cancel since $s_p^2=1$ and $t_p$ is a character on $\mathcal S$. Labels are uniform on a coset of the commuting complement $\mathcal S^\perp$. Thus $2k+h$ independent differences span $\mathcal S^\perp$ except with probability at most $2^{-h}$ by a union bound over nonzero linear functionals. Take the symplectic complement and measure each generator on a fresh copy for its sign. Equation~\eqref{as:readout} then gives fidelity $f$ with $O_f(k)$ copies by choosing $h$ sufficiently large.

\section{Typical encoders}

\stephead{Selected branches}
Fix a learner before drawing the encoder. For any protocol flagging some branches after $N$ examples, write $p$ for flag probability and $s$ for joint flag and success probability, averaged over the prior. For $\Lambda\le e$,
\begin{equation}
 s\le p[F_0(N)+(C_0/2)\sqrt{\Lambda/e}]+2\delta_N\sqrt p .
 \label{eq:flag}
\end{equation}
Sum Eq.~\eqref{as:exchange} only over flagged branches as in Sec.~SII. Both experiments have the same training marginal. For the joint effect $H$ the two norms $\|H^{1/2}\psi\|,\|H^{1/2}T\psi\|$ are thus at most $\sqrt p$ and differ by at most $\delta_N$ by Eq.~\eqref{vs:delta}. Subtract their squares.

\stephead{Testing the retained state}
Put $u=F_0(n)$ and suppose $u+\eps<1$. Given encoder $U$ and record $c$, let $\sigma$ be the retained state and $E_c$ the singlet check pulled back through the decoder to $QRA$. Its conditional score is $\tr\sigma B$ for the unknown effect $B=\tr_{RA}[(I_Q\otimes\tau)E_c]$. With $\ell=\lfloor\eps K/8\rfloor$ additional pairs form $A=\ell^{-1}\sum_i E_{c,i}$ acting on the same register and distinct fresh pairs. Choose a smooth $0\le g\le1$, zero below $u+\eps/2$ and above 2, one on $[u+3\eps/4,1]$. Translated cutoffs give uniformly bounded first and second absolute Fourier moments at fixed $\eps$. Flag with Kraus operator $g(A)$, complete by $(I-g(A)^2)^{1/2}$ and discard the extra pairs.

Let $V_0$ append a fixed product purification of the $\ell$ fresh pairs, and $\Pi=V_0V_0^\dagger$. Operators act trivially on purifying registers. Distinct summands satisfy $V_0^\dagger E_{c,i}E_{c,j}V_0=B^2$ by independence, in the indicated order even though they share $Q$. Thus $V_0^\dagger A V_0=B$ and
\begin{equation}
 0\le V_0^\dagger A(I-\Pi)AV_0\le (B-B^2)/\ell\le I/(4\ell).
\end{equation}
For the block diagonal part $A_0$ relative to $\Pi$, $\|\Delta\|=\|A-A_0\|\le1/(2\sqrt\ell)$. Duhamel's formula bounds the difference of the two exponentials at time $t$ by $|t|\|\Delta\|$. Iterating once leaves a remainder bounded by $t^2\|\Delta\|^2/2$ after the linear term. That term is off diagonal. Fourier inversion therefore gives
\begin{equation}
 \|V_0^\dagger g(A)V_0-g(B)\|=O_\eps(\ell^{-1}),\qquad
 \|(I-\Pi)g(A)V_0\|=O_\eps(\ell^{-1/2}).
\end{equation}
Tracing out all appended systems kills the cross terms because $\Pi$ fixes a single appended vector. The weight outside $\Pi$ is at most $\|(I-\Pi)g(A)V_0\|^2$, so the unnormalized flag output differs in trace norm by $O_\eps(1/\ell)$ from $g(B)\sigma g(B)$.

\stephead{Tail bound}
Take $N=n+\ell$. Averaging over the encoder and the original record, set $p_0=\E\tr\sigma g(B)^2$. We obtain
\begin{equation}
 p=p_0+O_\eps(1/\ell),\qquad
 s=\E\tr\sigma B g(B)^2+O_\eps(1/\ell)
 \ge (u+\eps/2)p-O_\eps(1/\ell).
\end{equation}
Now $F_0(N)-u\le3\ell/(4K)\le3\eps/32$. For $m\le c_\eps m_*$ choose $c_\eps>0$ small enough and $d/e$ large enough that the memory correction in Eq.~\eqref{eq:flag} is at most $\eps/8$. Consequently
\begin{equation}
 \eps p/4\le 2\delta_N\sqrt p+O_\eps(1/\ell),\qquad
 p_0=O_\eps(\delta_N^2+1/\ell)=O_\eps(r/L).
\end{equation}
By $B\le (u+3\eps/4)I+g(B)^2$, any encoder scoring above $u+\eps$ has conditional mean $\E_{c|U}\tr\sigma g(B)^2>\eps/4$. Markov's inequality thus gives probability at most $4p_0/\eps$. Applying the same argument before averaging over $c$ gives the joint version. If $m=o(m_*)$, boundedness and the upper tail give $\E(f_{\mathcal L}-u)_+=o(1)$. For a learner of mean score at least $u-o(1)$ the negative part then also has vanishing expectation.

\section{One pair for a reversible code}

\stephead{Symmetry and the physical constraint}
A common random rotation of all accessible slots turns any fixed $W$ into a Haar isometry and gives the same averaged recovered channel $\mathcal L$ for every $W$. For a uniform Pauli $U$ phased to determinant one, apply $U^\dagger$ to each training reference. Singlet invariance makes these the examples for $W(U\otimes I_e)$, with the unchanged message corresponding to input $U^\dagger XU$. Applying $U$ at output thus Pauli-twirls $\mathcal L$, preserving singlet fidelity. The twirl diagonalizes its Choi state in the Bell basis. The total nonidentity Pauli probability bounds the half diamond error by convexity and is attained by the singlet test. This proves Eq.~\eqref{eq:diamond} since the test lower bounds the error for any learner.

For a channel $\mathcal D$ from $X$ to a qubit, the pulled-back check $H=(\id\otimes\mathcal D^\dagger)(P^-)$ satisfies the necessary and sufficient Choi conditions~\cite{choi} for a unital adjoint,
\begin{equation}
 H\ge0,\qquad \tr_{R_{\rm test}}H=I_X/2 .
 \label{eq:choi}
\end{equation}
Writing $S_R,S_A$ for reference and accessible swaps, twirling on $A$ gives $M_2=[I-S_R/(de)+(S_R/e-I/d)S_A]/[4(d^2-1)]$. Indeed its accessible factors lie in the span of $I,S_A$ and the corresponding partial traces against these give $I/4,S_R/(4e)$.

\stephead{Classical optimum}
Normalize a nonzero training effect to a state $\rho$. Contracting $M_2$ and using $M_1=I/(2d)$ gives score $1/4+\tr[H(\rho-\rho_R\otimes I_A/d)]/h$, where $h=2de(1-d^{-2})$. Any seed $\rho$ is attainable by jointly rotating $H,\rho$ under $U(2)\times U(d)$ with measurement density $2d$ times the rotated seed. For $\rho=\hat\tau$ the reference is flat and inverting the candidate gives $\tr H\rho=1$, hence $F_{\rm pgm}(1)=1/4+3/(4h)$.

For the optimum, refine the training measurement to pure effects. In Schmidt bases write the seed vector as $\sqrt{1-x}\ket{00}+\sqrt{x}\ket{11}$, $0\le x\le1/2$. Put $u=H_{00,00}$ and $v=H_{11,11}$. Both are at most $1/2$, and $|H_{00,11}|\le\sqrt{uv}$. On the other $d-2$ coordinates the least penalty places all weight on reference index 1. Thus
\begin{equation}
 \tr[H(\rho-\rho_R\otimes I_A/d)]\le
 (1-x)u+xv+2\sqrt{x(1-x)uv}
 -\frac{1/2+(d-2)x/2+(1-2x)(u-v)}{d}.
\end{equation}
The linear coefficients $1-x-(1-2x)/d$ and $x+(1-2x)/d$ are nonnegative. Equality at $u=v=1/2$ is realized by the projector onto $(\ket{00}+\ket{11})/\sqrt2$ plus $\ket{1}\bra{1}/2$ on each remaining output coordinate. At this point the remaining objective is $1/2-1/(2d)+\sqrt{x(1-x)}-\alpha x$, where $\alpha=(d-2)/(2d)$. Its maximizing $x$ is $(1-\alpha/\sqrt{1+\alpha^2})/2$. This proves Eq.~\eqref{eq:one} for classical storage.

\stephead{Coherent optimum and rigidity}
In each accessible sector $\Pi_\pm=(I\pm S_A)/2$, $M_2$ factors into the normalized identity there and $\omega_\pm=(eI\pm S_R)/(8e)$ on the references. For each unit sector vector the diagonal block of $H$ has trace one by Eq.~\eqref{eq:choi}, giving at most $(e+1)/(8e)$ per sector after averaging. Measure the sector and rotate the training reference to select a triplet Bell check for $+$ or a singlet for $-$. This attains both bounds.

At equality compose $C\otimes I_{A_2}$ with the decoder Kraus maps to obtain $L_j$. Each deficit against $(e+1)I/(8e)-\omega_\pm$ is nonnegative. Their sum over sector bases and integral over records vanish, so each check vector $(I\otimes L_j(\cdot\otimes x)^\dagger)\ket{\psi^-}$ lies in the top eigenspace almost everywhere, for every sector vector $x$ by linearity. Thus $L_j(\cdot\otimes x)$ is scalar on antisymmetric inputs and traceless on symmetric inputs. Hence $\sum_jL_j^\dagger L_j=C^\dagger C\otimes I_{A_2}$ has a minus-minus block scalar on $R_1$ and a minus-plus block traceless there.

Expand $C^\dagger C=I\otimes B_0+\sum_{i=1}^3\sigma_i\otimes B_i$ in Pauli matrices. Then $\Pi_-(B_i\otimes I)\Pi_-=0$ for $i>0$. A normalized wedge of orthogonal unit vectors $u,v$ gives $\langle u|B_i|u\rangle+\langle v|B_i|v\rangle=0$. For $d\ge3$, including a third orthogonal vector and using all three pairs forces every expectation to vanish. Thus $B_i=0$ for $i>0$. The cross block yields $\Pi_-(B_0\otimes I)\Pi_+=0$, so $B_0\otimes I$ commutes with swap. This forces $B_0$ to be scalar. Almost every nonzero $C$ therefore has rank $2d$, attainable by saving the pair. At $d=2,e=1$ the classical optimum already coincides with the coherent one. This rank argument uses exact saturation.

\section{Several pairs with unrestricted storage}

\stephead{Eliminating the accessible dimension}
For $t=n+1$ Schur-decompose $A^{\otimes t}$~\cite{schur}. In block $\lambda$ the Haar twirl makes the unitary factor independently maximally mixed, so it can be regenerated locally. With $f^\lambda$ the permutation dimension, the remaining unnormalized state in a real orthogonal basis is
\begin{equation}
 K_\lambda=\frac{f^\lambda}{t!(2e)^t}
 \sum_{\pi\in S_t}e^{c(\pi)}P^R_\pi\otimes\lambda(\pi),\qquad
 F_{\rm coh}(n)=\sum_\lambda\max_{H_\lambda\ge0,\ \tr_{R_t}H_\lambda=I/2}\tr K_\lambda H_\lambda .
 \label{eq:schur}
\end{equation}
Indeed $\tr_{A^t}(M_tP^A_\pi)=e^{c(\pi)}P^R_{\pi^{-1}}/(2e)^t$ by the partner cycles and singlet transposition. Orthogonality of representation matrices inverts these traces. Only partitions with at most $2e$ rows occur since all slots occupy the same $2e$-dimensional image. These exist for every $d\ge2e$. This measurement uses the message, so it gives no compression across the delay.

\stephead{Two examples}
For $t=3$ write $+,-,s$ for trivial, sign and standard types. After removing $f^\lambda/(48e^3)$, summing the three classes with weights $e^3,e^2,e$ gives eigenvalues $p=e(e+1)(e+2)$, $z=e(e-1)(e-2)$ and $b=e(e^2-1)$ on the respective simultaneous types. Twirl each check under joint qubit rotations. On the references, spin $3/2$ carries the trivial permutation type, while spin $1/2$ has a standard multiplicity space. Index this multiplicity by the spin $0,1$ of $R_1R_2$. Writing $D'$ for the spin-$3/2$ block gives
\begin{equation}
 H_\lambda=I_{3/2}\otimes D'\ \oplus\ I_{1/2}\otimes C,\qquad
 C,D'\ge0,\quad C_{00}=I_\lambda/4,\quad C_{11}+2D'=3I_\lambda/4.
\end{equation}
Indeed the partial traces over $R_3$ give factors $2$ on the singlet, and $2/3,4/3$ on the triplet for the two total spins in increasing order, by their dimensions. Cross terms vanish by rotation invariance.

For $\lambda=+$ the unscaled score is $4pD'+2b\tr C$, maximal at $C_{11}=0$ with value $(3p+b)/2$. For $\lambda=-$ replace $p$ by $z$, giving $2b$ at $D'=0$ (the missing block at $e=1$ contributes zero). For $\lambda=s$ use matching real standard bases. The trivial and sign lines in $s\otimes s$ are $\Phi^+=(\ket{00}+\ket{11})/\sqrt2$ and $\Psi^-=(\ket{01}-\ket{10})/\sqrt2$. The unscaled score becomes
\begin{equation}
 4b+2(p-b)\langle\Phi^+|C|\Phi^+\rangle+2(z-b)\langle\Psi^-|C|\Psi^-\rangle.
\end{equation}
The diagonal bounds $1/4,3/4$ and positivity give $|\langle 00|C|11\rangle|\le\sqrt3/4$, hence $\langle\Phi^+|C|\Phi^+\rangle\le(2+\sqrt3)/4$. Since $z\le b$, we want zero overlap with $\Psi^-$. Both bounds are attained by $4C=|v\rangle\langle v|+|w\rangle\langle w|$ with $v=\ket{00}+\sqrt3\ket{11}$ and $w=\ket{01}+\ket{10}$. Weighting the optima by $1,1,2$ and dividing by $48e^3$ yields Eq.~\eqref{eq:two}.

\stephead{Classical benchmark}
For the square-root measurement, inverting the candidate and returning the maximally mixed qubit off its image gives check $e\hat\tau+I_R\otimes(I_A-2e\hat\tau_A)/4$. Put $X=(M_n^{-1/2}\otimes I_{RA})M_{n+1}$. Integrating this check against the outcome weight $\tr[M_n^{-1/2}\hat\tau^{\otimes n}M_n^{-1/2}\tau^{\otimes n}]$ over both independent priors gives $F_{\rm pgm}(n)=1/4+e\tr X^2-(e/2)\tr[(\tr_{R_{\rm test}}X)^2]$. At $d=8,e=2$ this yields $0.273810$ and $0.296639$ for $n=1,2$. Only a lower bound on $F_{\rm cl}(2)$ follows.
\fi

\begin{thebibliography}{99}
\bibitem{kl} E. Knill and R. Laflamme, Theory of quantum error-correcting codes, \href{https://doi.org/10.1103/PhysRevA.55.900}{Phys. Rev. A \textbf{55}, 900 (1997)}.
\bibitem{kribs} D. Kribs, R. Laflamme, and D. Poulin, Unified and generalized approach to quantum error correction, \href{https://doi.org/10.1103/PhysRevLett.94.180501}{Phys. Rev. Lett. \textbf{94}, 180501 (2005)}.
\bibitem{hp} P. Hayden and J. Preskill, Black holes as mirrors: Quantum information in random subsystems, \href{https://doi.org/10.1088/1126-6708/2007/09/120}{J. High Energy Phys. 09 (2007) 120}.
\bibitem{bisio} A. Bisio, G. Chiribella, G. M. D'Ariano, S. Facchini, and P. Perinotti, Optimal quantum learning of a unitary transformation, \href{https://doi.org/10.1103/PhysRevA.81.032324}{Phys. Rev. A \textbf{81}, 032324 (2010)}.
\bibitem{sentis} G. Sent\'is, J. Calsamiglia, R. Mu\~noz-Tapia, and E. Bagan, Quantum learning without quantum memory, \href{https://doi.org/10.1038/srep00708}{Sci. Rep. \textbf{2}, 708 (2012)}.
\bibitem{yoshida} S. Yoshida, J. Miyazaki, and M. Murao, Quantum advantage in storage and retrieval of isometry channels, \href{https://doi.org/10.1103/fdvq-9m8m}{Phys. Rev. Lett. \textbf{136}, 190601 (2026)} and \href{https://doi.org/10.1103/34df-l36k}{Erratum, Phys. Rev. Lett. \textbf{137}, 139901 (2026)}.
\bibitem{inverse} S. Yoshida, A. Soeda, and M. Murao, Universal construction of decoders from encoding black boxes, \href{https://doi.org/10.22331/q-2023-03-20-957}{Quantum \textbf{7}, 957 (2023)}.
\bibitem{adjoint} S. Yoshida, A. Soeda, and M. Murao, Universal adjointation of isometry operations using conversion of quantum supermaps, \href{https://doi.org/10.22331/q-2025-05-20-1750}{Quantum \textbf{9}, 1750 (2025)}.
\bibitem{leone} L. Leone, S. F. E. Oliviero, S. Lloyd, and A. Hamma, Learning efficient decoders for quasichaotic quantum scramblers, \href{https://doi.org/10.1103/PhysRevA.109.022429}{Phys. Rev. A \textbf{109}, 022429 (2024)}.
\bibitem{cheng} C. Cheng and C. Li, No-go theorems for optimal quantum error correction with unknown noise, \arx{2612.34378} (2026).
\bibitem{li} Z. Li, E. Theil, A. W. Harrow, and I. Chuang, An exponential sample-complexity advantage for coherent quantum inference, \arx{2605.21457} (2026).
\bibitem{an} Z. An, Exponential advantage of quantum over classical references in leakage detection, \arx{2609.36541} (2026).
\bibitem{choi} M.-D. Choi, Completely positive linear maps on complex matrices, \href{https://doi.org/10.1016/0024-3795(75)90075-0}{Linear Algebra Appl. \textbf{10}, 285 (1975)}.
\bibitem{mem} A. Bisio, G. M. D'Ariano, P. Perinotti, and M. Sedl\'ak, Memory cost of quantum protocols, \href{https://doi.org/10.1103/PhysRevA.85.032333}{Phys. Rev. A \textbf{85}, 032333 (2012)}.
\bibitem{turobos} F. Turobo\'s, L. Marcinkowska, and Z. Pucha{\l}a, Quantum and classical memory for storage and retrieval of quantum measurements, \arx{2610.36972} (2026).
\bibitem{chen} S. Chen, J. Cotler, H.-Y. Huang, and J. Li, Exponential separations between learning with and without quantum memory, \href{https://doi.org/10.1109/FOCS52979.2021.00063}{in \emph{Proceedings of the 62nd IEEE Symposium on Foundations of Computer Science (FOCS 2021)} (IEEE, 2022), pp.~574--585}.
\bibitem{schumacher} B. Schumacher, Sending entanglement through noisy quantum channels, \href{https://doi.org/10.1103/PhysRevA.54.2614}{Phys. Rev. A \textbf{54}, 2614 (1996)}.
\bibitem{sm} See Supplemental Material for the uniform comparison and its consequences (Secs.~SI--SIII), implementation of the decoder (Sec.~SIV), Clifford and typical-encoder results (Secs.~SV and SVI), and exact finite-size calculations (Secs.~SVII and SVIII).
\bibitem{lloyd} S. Lloyd, M. Mohseni, and P. Rebentrost, Quantum principal component analysis, \href{https://doi.org/10.1038/nphys3029}{Nat. Phys. \textbf{10}, 631 (2014)}.
\bibitem{kimmel} S. Kimmel, C. Y.-Y. Lin, G. H. Low, M. Ozols, and T. J. Yoder, Hamiltonian simulation with optimal sample complexity, \href{https://doi.org/10.1038/s41534-017-0013-7}{npj Quantum Inf. \textbf{3}, 13 (2017)}.
\bibitem{go} B. Go, H. Kwon, S. Park, D. Patel, and M. M. Wilde, Sample-based Hamiltonian and Lindbladian simulation: Non-asymptotic analysis of sample complexity, \href{https://doi.org/10.1088/2058-9565/ae075b}{Quantum Sci. Technol. \textbf{10}, 045058 (2025)}.
\bibitem{schur} D. Bacon, I. L. Chuang, and A. W. Harrow, Efficient quantum circuits for Schur and Clebsch-Gordan transforms, \href{https://doi.org/10.1103/PhysRevLett.97.170502}{Phys. Rev. Lett. \textbf{97}, 170502 (2006)}.
\bibitem{yang} Y. Yang, G. Chiribella, and D. Ebler, Efficient quantum compression for ensembles of identically prepared mixed states, \href{https://doi.org/10.1103/PhysRevLett.116.080501}{Phys. Rev. Lett. \textbf{116}, 080501 (2016)}.
\bibitem{collins} B. Collins, S. Matsumoto, and J. Novak, The Weingarten calculus, \href{https://doi.org/10.1090/noti2474}{Notices Am. Math. Soc. \textbf{69}, 734 (2022)}.
\bibitem{pgm} P. Hausladen and W. K. Wootters, A ``pretty good'' measurement for distinguishing quantum states, \href{https://doi.org/10.1080/09500349414552221}{J. Mod. Opt. \textbf{41}, 2385 (1994)}.
\bibitem{webb} Z. Webb, The Clifford group forms a unitary 3-design, \href{https://doi.org/10.26421/QIC16.15-16-8}{Quantum Inf. Comput. \textbf{16}, 1379 (2016)}.
\bibitem{montanaro} A. Montanaro, Learning stabilizer states by Bell sampling, \arx{1707.04012} (2017).
\bibitem{gnw} D. Gross, S. Nezami, and M. Walter, Schur-Weyl duality for the Clifford group with applications: Property testing, a robust Hudson theorem, and de Finetti representations, \href{https://doi.org/10.1007/s00220-021-04118-7}{Commun. Math. Phys. \textbf{385}, 1325 (2021)}.
\end{thebibliography}
\end{document}